%% file: main.tex
\documentclass[conference]{IEEEtran}
\IEEEoverridecommandlockouts
\usepackage{cite}
\usepackage{amsmath,amssymb,amsfonts}
\usepackage{algorithmic}
\usepackage{graphicx}
\usepackage{textcomp}
\usepackage{xcolor}
\usepackage{enumitem}
\usepackage{booktabs}
\usepackage{hyperref}
\usepackage[a4paper, total={184mm,239mm}]{geometry}
\def\BibTeX{{\rm B\kern-.05em{\sc i\kern-.025em b}\kern-.08em
    T\kern-.1667em\lower.7ex\hbox{E}\kern-.125emX}}

\usepackage{xcolor}
\usepackage{todonotes}

\definecolor{CommentBg}{HTML}{EEE7F5}
\definecolor{CommentBorder}{HTML}{B9A3CC}

\begin{document}

\title{ZK-HMC: Certifying Sequential Circuit Safety in Zero Knowledge\\
}

\author{\IEEEauthorblockN{Sirui Shen}
\IEEEauthorblockA{
\textit{Centrum Wiskunde \& Informatica}\\
Amsterdam, the Netherlands \\
sirui.shen@cwi.nl}
\and
\IEEEauthorblockN{Emily Yu}
\IEEEauthorblockA{
\textit{Leiden University}\\
Leiden, the Netherlands \\
z.yu@liacs.leidenuniv.nl}
\and
\IEEEauthorblockN{Chenglu Jin}
\IEEEauthorblockA{
\textit{Centrum Wiskunde \& Informatica}\\
Amsterdam, the Netherlands \\
chenglu.jin@cwi.nl}
}


\maketitle

\input{chapters/Abstract}


\input{chapters/Introduction}
\input{chapters/Preliminaries}

\input{chapters/Threat_model}

\input{chapters/Protocol}
\input{chapters/Implementation}
\input{chapters/Conclusion}

\input{chapters/Acknowledgement}
\bibliographystyle{IEEEtran}
\bibliography{reference}

\end{document}

%% file: chapters/Abstract.tex
\begin{abstract}
Sequential model checking provides unbounded safety guarantees for stateful hardware, yet existing privacy-preserving hardware verification frameworks do not support such guarantees for gate-level design. In this paper, we present ZK-HMC, a privacy-preserving framework for certifying the unbounded safety of sequential circuits without revealing their proprietary transition logic. Building on secret-formula property checking, our framework extends zero-knowledge hardware verification from combinational equivalence checking to sequential model checking. ZK-HMC establishes safety by verifying public invariants against the committed private transition relation. Specifically, the protocol validates the invariant certificate by checking three UNSAT obligations corresponding to initialization, inductiveness, and safety. Turning this formulation into a complete privacy-preserving verification framework requires addressing three key challenges: binding witness circuits to the committed design, providing additional functional assurance, and reducing the cost of zero-knowledge refutation checking. We first propose a hierarchical zero-knowledge read-only memory (ZK-ROM) that binds refutations over reduced witness circuits to the complete committed design. For additional functional assurance, we develop ZK-Sim, a zero-knowledge satisfiability-checking protocol that supports simulation of the same committed circuit under multiple verifier-selected inputs. Finally, to improve efficiency, we optimize the VOLE-based zero-knowledge refutation proof by reducing private ZK-ROM reads from three to two per resolution step, lowering the commitment and memory-consistency checking overhead. We implement ZK-HMC and evaluate it on selected HWMCC'25 benchmarks. The results demonstrate the feasibility of ZK-HMC on sequential hardware designs, including circuits with up to $43,270$ AND gates. 
\end{abstract}

%% file: chapters/Introduction.tex
\section{Introduction}

With the continuous development of the semiconductor industry, modern chips have become increasingly integrated. System-on-chip (SoC), which integrates a wide range of intellectual property (IP) cores, has become a dominant paradigm for advanced chips. In the hardware supply chain, system integrators often need to incorporate third-party IP (3PIP) into their SoCs. However, 3PIP transactions involve an inherent tension between the interests of IP vendors and buyers. Before completing a transaction, the vendor seeks to protect sensitive design details and intellectual property, whereas the buyer requires assurance that the IP satisfies the claimed functional correctness and safety properties prior to purchase. Addressing these conflicting requirements is a fundamental challenge in secure 3PIP integration.

Privacy-preserving hardware verification protocols enable a prover to convince a verifier of the correctness of a circuit without revealing its underlying design. Prior work has explored a variety of cryptographic techniques for this purpose, including homomorphic encryption~\cite{gouert2020romeo,konstantinou2015privacy}, multi-party computation~\cite{mouris2023text,hashemi2022garbled}, and zero-knowledge proofs~\cite{mouris2020pythia,mouris2022zk}. Most work in this research line focuses on simulation-based testing tasks. While such approaches provide some confidence about basic functional correctness, they cannot provide formal guarantees.

Recent work has demonstrated the feasibility of integrating formal verification with privacy-preserving mechanisms. ZK-CEC~\cite{shen2026proving} proposed zero-knowledge combinational equivalence checking. BlindMarket~\cite{liu2026blindmarket} performs bounded SAT-based verification within secure computation, but its guarantees are restricted to a finite unrolling depth, hence incomplete. More recently, Berrang et al.~\cite{berrang2026zero} show that model checking of reactive systems can be done against a secret transition system in zero knowledge for $\omega$-regular languages using ranking functions, but their formulations do not directly support gate-level designs with experiments focusing on liveness properties only.

To bridge these gaps, we present ZK-HMC, a zero-knowledge protocol for verifying the safety of sequential circuits. ZK-HMC \textbf{establishes unbounded safety of proprietary sequential hardware without revealing its secret transition logic} via three SAT queries associated with an inductive invariant. 
More specifically, we first introduce a hierarchical framework for zero-knowledge read-only memory (ZK-ROM), which authenticates private clause reads against a committed design. Then in addition to safety certification, we present ZK-Sim to support repeated zero-knowledge simulation of the same committed circuit, and an optimization of zero-knowledge refutation that reduces private ZK-ROM accesses per resolution step in an UNSAT proof. Finally, we implement ZK-HMC and evaluate it on benchmarks from the hardware model checking competition HWMCC'25~\cite{hwmcc25}, showing that privacy-preserving unbounded hardware safety verification is practical for representative sequential designs.

\vspace{4pt}
\noindent
\textbf{Our contributions.} \par
\vspace{-4pt}
\begin{itemize}[leftmargin=*]
    \item We propose a zero-knowledge framework for privacy-preserving certification of sequential hardware safety. 
    \item We introduce a zero-knowledge simulation protocol over the same committed circuit, which complements formal verification. This allows the verifier to validate the behavior of the committed circuit without learning its internal logic.
    \item We introduce a hierarchical zero-knowledge read-only memory (ZK-ROM) construction that enables binding partial circuits to the committed full design. 
    \item We present an implementation for zero-knowledge safety model checking. Experimental results demonstrate the practicality of our approach.
    \item We also optimize the resolution procedure from~\cite{luo2022proving,shen2026proving} by eliminating unnecessary VOLE commitment generation.
\end{itemize}

%% file: chapters/Preliminaries.tex
\section{Preliminaries}

\subsection{AIGs and CNF Encoding}

\noindent
\textbf{AIG Representation.}
Following the AIGER format~\cite{biere2007aiger} used in the Hardware Model Checking Competition, we consider circuits encoded as and-inverter graphs (AIGs)~\cite{biere2007aiger,biere2011aiger,froleyks2025introducing}.
For simplicity, our protocol does not consider environment constraints.
A circuit model is described by a tuple $M = (I,L,R,F,P)$, where $I$ is an ordered set of primary inputs and $L$ is an ordered set of latches.
The predicate $R$ characterizes the reset states of the circuit, while $F$ is the transition predicate relating two consecutive states.
The predicate $P$ characterizes the good states satisfying the safety property.
The Boolean logic of the circuit is represented using two-input AND gates with optional negation on their incoming edges.

When referring to a sequence of states, we use subscripts to indicate the corresponding time frames.
For example, $F_{i,i+1}$ denotes the transition predicate between
states $i$ and $i+1$. 
For simplicity, since the reset predicate is only evaluated at the initial time frame in our setting, we use $R$ and $R_0$ interchangeably. 
Similarly, when the time frame is clear from the context, we omit the subscript and use $P$ to denote a generic time-frame instance $P_i$.

\noindent
\textbf{CNF Encoding.}
Our protocol operates on formulas in conjunctive normal form (CNF).
We translate the Boolean functions represented by AIGs into CNFs using Tseitin encoding~\cite{tseitin1983complexity}.

\subsection{SAT-based Model Checking}
\label{sec:safety-check}
\noindent
\textbf{Model.}
Consider a circuit model $M$. 
A trace of length $n \geq 0$ consists of $n+1$ time frames.
Each frame assigns Boolean values to the inputs and latches, with internal gate values determined by the AIG semantics.
A trace is valid if its initial frame satisfies $R_0$ and each pair of consecutive frames satisfies $F_{i,i+1}$.
A valid trace is \emph{bad} if its final frame violates $P$.
A bad trace of length $n$ corresponds to a satisfying assignment of
\begin{equation}
    R_0
    \land
    \bigwedge_{i=0}^{n-1} F_{i,i+1}
    \land
    \neg P_n.
    \label{eq:bad-trace}
\end{equation}
The circuit is safe if no bad trace exists for any $n \geq 0$, meaning that the safety property holds at every reachable state.

\noindent
\textbf{Inductive Invariants.}
We use a public inductive invariant $Inv$ over the input variables $I$ and the latch variables $L$ as the safety certificate. Certifying safety requires the following conditions to be valid:
\begin{align}
    R
    &\implies \mathit{Inv},
    && \text{(Base)}
    \label{eq:inv-base}
    \\
    \mathit{Inv}_0 \land F_{0,1}
    &\implies \mathit{Inv}_1,
    && \text{(Step)}
    \label{eq:inv-step}
    \\
    \mathit{Inv}
    &\implies P.
    && \text{(Property)}
    \label{eq:inv-property}
\end{align}
The Base condition requires $\mathit{Inv}$ to hold in every reset state, while the Step condition requires it to be preserved by every transition from a state satisfying $\mathit{Inv}$.
The property condition requires $\mathit{Inv}$ to be a strengthening of $P$. The three conditions are sufficient to prove the safety of $M$.


\noindent
\textbf{Reduced Witness Circuit.} A witness circuit~\cite{froleyks2025introducing} is an
auxiliary circuit
$W=(I_w,L_w,R_w,F_w,P_w)$, with its own inputs, latches,
reset, transition, and safety predicate.
Certification establishes both that $P_w$ is an inductive
invariant of $W$ and that safety of $W$ implies safety
of the original circuit $M$.

In our reduced construction, we retain the original
reset predicate $R_w=R$, and use the public invariant
as the witness safety predicate $P_w=Inv$.
The transition relation $F_w$ retains only \emph{part of} the original transition relation $F$ needed to prove
inductiveness. Specifically, its CNF clauses are selected
from the original transition encoding, preserving variable
identities. Thus every transition satisfying $F$
also satisfies $F_w$. Proving
$Inv_0 \land F_w \land \neg Inv_1$ UNSAT therefore
establishes inductiveness for the original circuit.

The reset correspondence holds by construction.
Our zero-knowledge protocol authenticates the selected
transition clauses against the committed design.
The remaining three checks for verifying a witness circuit are
formalized below.


\noindent
\textbf{Safety Obligations.}
Each implication above can be checked by proving that its antecedent conjoined with the negation of its consequent is UNSAT.
Let $\mathrm{CNF}(G)$ denote an equisatisfiable Tseitin encoding of a Boolean formula $G$, including the assertion that $G$ holds.
The three conditions therefore give rise to the following CNF formulas:
\begin{align}
    \Phi_{\mathrm{base}}&=\mathrm{CNF}\bigl(R \land \neg \mathit{Inv}\bigr),\label{eq:cnf-base}\\
    \Phi_{\mathrm{step}}&=\mathrm{CNF}\bigl(\mathit{Inv}_0\land F_w\land \neg \mathit{Inv}_1\bigr),\label{eq:cnf-step}
    \\\Phi_{\mathrm{bad}}&=\mathrm{CNF}\bigl(\mathit{Inv} \land \neg P\bigr).\label{eq:cnf-property}
\end{align}
The invariant $\mathit{Inv}$ is a valid inductive safety certificate precisely when all three formulas are UNSAT.
These three obligations form the logical basis of our zero-knowledge protocol.

\subsection{Secret-Formula Property Checking in Zero-knowledge}
\label{sec:prelim-secret-formula}

\noindent
\textbf{Resolution Refutation.}
The unsatisfiability of a CNF formula can be certified by a resolution refutation.
Given two clauses $c_1=(x\lor\alpha)$ and $c_2=(\neg x\lor\beta)$, resolution on the pivot $x$ derives the resolvent $c_r=(\alpha\lor\beta)$.
A resolution refutation of a CNF formula $\Phi$ is a sequence of clauses in which each clause is either an original clause of $\Phi$ or a resolvent derived from two preceding clauses, and the final clause is the empty clause $\bot$.
Deriving $\bot$ certifies that $\Phi$ is UNSAT.
ZKUNSAT~\cite{luo2022proving} enables a prover to check a refutation proof in zero knowledge without revealing the refutation itself.

\noindent
\textbf{Refutation Proof in Zero-knowledge.}
We adopt the construction in ZKUNSAT~\cite{luo2022proving} for checking the refutation proof in zero-knowledge. Let $X$ be a formal polynomial variable; a resolution refutation can be arithmetized by encoding each clause $c$ as a univariate polynomial
\begin{equation}
    \text{Poly}[c](X)=\prod_{l\in c}(X-\phi(l)),
\end{equation}
where $\phi(l)$ maps each literal to a field element. 
Hence, the literals of a clause correspond to the roots of its polynomial, allowing clause relations and resolution steps to be checked as polynomial identities. A valid derivation ending in the empty clause concludes UNSAT. 
We refer to an example of this polynomial encoding in Appendix B of~\cite{shen2026proving}.

To verify these polynomial relations without revealing the clauses, ZKUNSAT employs a VOLE-based zero-knowledge backend~\cite{nielsen2012new,yang2021quicksilver,sun2025committed}. The prover commits to polynomial coefficients using VOLE commitments, while linear operations can be performed locally and multiplicative relations are checked in zero knowledge. Polynomial identities can further be verified through random evaluations, reducing polynomial relation checking to arithmetic relations over committed field elements.

Finally, the clauses used in different resolution steps must remain consistent with the committed refutation proof, which is enforced through ZK-ROM: input and derived clauses are committed once, while subsequent accesses return fresh commitments whose consistency with the stored entries is checked through a ROM consistency check. Such VOLE-based relation checking and ZK-ROM enable verification of a resolution refutation without revealing its derivation structure.

\noindent
\textbf{Secret-Formula Property Checking.}
Directly applying ZKUNSAT to a secret formula is insufficient for property checking because the verifier cannot determine whether the hidden formula faithfully represents the claimed system.
For example, a malicious prover could introduce contradictory clauses into the secret formula and trivially obtain an UNSAT instance.
ZK-CEC~\cite{shen2026proving} therefore separates the verification formula into a secret system component and a public property component.

Let $\Phi_{\mathrm{sys}}$ be a secret CNF formula representing the system and $\Phi_{\mathrm{bad}}$ be a public CNF formula representing a \textit{bad} state.
The verification goal is to prove
\begin{equation}
    \Phi_{\mathrm{sys}} \models \neg \Phi_{\mathrm{bad}}
    \label{eq:secret-formula-unsat}
\end{equation}
without revealing $\Phi_{\mathrm{sys}}$.
The shared interface contains the variables through which the secret system interacts with the public (bad) property condition.

To ensure soundness of secret-formula property checking, the blueprint requires the following four conditions:
\begin{enumerate}
    \item 
    The public formula $\Phi_{\mathrm{bad}}$ must correctly encode the property-violation condition and must be satisfiable.
    \item 
    $\Phi_{\mathrm{sys}}\land\Phi_{\mathrm{bad}}$ must be unsatisfiable.
    \item 
    The secret formula $\Phi_{\mathrm{sys}}$ must be satisfiable.
    \item 
    The secret and public components must share variables only through a designated interface.
\end{enumerate}
The four conditions prevent the prover from establishing UNSAT through a contradiction contained entirely within either formula component or through undeclared variables.

%% file: chapters/Threat_model.tex
\section{Problem Setting and Threat Model}
\label{sec:threat_model}

\noindent
\textbf{Problem Setting.}
We consider a hardware IP vendor as the prover and a system integrator as the verifier. The prover commits to a sequential circuit model $M$, where $F$ is secret, and wants to convince the verifier that the committed $M$ satisfies the safety property under public reset predicate $R$ and property predicate $P$. Before safety checking, the verifier may challenge the prover multiple times with arbitrary input vectors and latch states for circuit evaluation. For each challenge, the prover returns the corresponding output and proves in zero-knowledge that the resulting input–output pair satisfies the transition predicate $F$. Subsequently, the prover provides a public invariant $\mathit{Inv}$ as a safety certificate and uses this certificate to provide the verifier with a zero-knowledge proof that $M=(I,L,R,F,P)$ satisfies the desired safety property. 

\noindent
\textbf{Threat Model.}
We consider a malicious two-party setting in which either the prover or the verifier may deviate arbitrarily from the protocol. A malicious prover may attempt to convince the verifier of a false model checking result, for example by using a forged transition relation or refutation that is not properly bound to the committed design. Conversely, a malicious verifier may attempt to learn information about the prover's private design beyond the explicitly allowed leakage.

\noindent
\textbf{Goal.}
Our protocol aims to satisfy the following properties:

\begin{itemize}[leftmargin=*]
    \item \textbf{Completeness.} 
    If the public invariant is a valid inductive safety certificate for a model $M$ and both parties follow the protocol honestly, the verifier accepts.
    \item \textbf{Soundness.} 
    If $M$ does not satisfy $P$, the probability that a verifier accepts a proof from a malicious prover with negligible probability. 
    
    \item \textbf{Zero-knowledge.} The verifier learns that $M\models P$ but nothing about the transition relation $F$ of $M$ except the publicly defined leakage below. 
\end{itemize}

\noindent
\textbf{Leakage.}
The verifier learns the public invariant, the input-output behavior revealed by queries in ZK-Sim, and proof structural leakage. 
Both the disclosed invariant, viewed as certification-induced leakage~\cite{berrang2026zero}, and the input-output behavior exposed through the public interface are treated as part of the public statement.
The proof leakage includes the respective clause counts of the complete transition circuit and the witness circuit used for safety checking, as well as the numbers of resolvents in the refutation proof and in each compressed resolution step. Consistent with~\cite{shen2026proving}, disclosure of the first two is permitted in our protocol and reveals the size of the design to the verifier. For the latter, as in~\cite{luo2022proving, shen2026proving}, the leaked information is insufficient for the verifier to infer the structure of the original circuit.

%% file: chapters/Protocol.tex
\section{Zero-knowledge Model Checking Protocol}
\label{sec:protocol}

\subsection{Overview of the Protocol}

Our protocol applies the secret-formula property-checking blueprint in Sec.~\ref{sec:prelim-secret-formula} to hardware model checking. In our setting, the reset predicate $R$, the invariant $\mathit{Inv}$, and the public safety predicate $P$ are public, whereas the AIG logic implementing the transition function remains secret. The prover commits to this secret AIG logic before executing the verification protocol.

Recall that safety certification requires checking the Base, Step, and Property obligations defined in Sec.~\ref{sec:safety-check}. The Base and the Property obligations contain only public information and can therefore be checked directly by the verifier. In contrast, the Step obligation depends on secret AIG logic and is verified using the secret-formula property-checking blueprint.

For proving Step obligation in zero knowledge, we decompose it into a secret system and a public violation description:
\begin{align}
    \Phi^{\mathrm{sys}}_{\mathrm{step}} &= \mathrm{CNF}(F_{0,1}), \\
    \Phi^{\mathrm{bad}}_{\mathrm{step}} &= \mathrm{CNF}\bigl(\mathit{Inv}_0 \land \neg \mathit{Inv}_1\bigr).
\end{align}
The secret system encodes the transition relation between two consecutive frames, while the public part describes a transition from a state satisfying the invariant to one violating it. 

For the Step obligation, the secret transition relation and the public invariant constraints interact through input variables and the current- and next-frame latch variables. Accordingly, the secret-formula decomposition must satisfy the four blueprint requirements introduced in Sec.~\ref{sec:prelim-secret-formula}. 


\subsection{Hierarchical ZK-ROM}
\label{sec:zkrom}

As the inductiveness check may only use a subset of the transition logic, a challenge in our protocol is to ensure 
that every selected clause belongs to the circuit the prover committed to. 

To address this, we propose a hierarchical ZK-ROM consisting of a main \emph{Design ROM} and one \emph{Refutation ROM} for each zero-knowledge refutation proof. The Design ROM is initialized once and stores the CNF encoding of the committed transition relation. Each Refutation ROM imports only the clauses needed for its proof, together with the public
invariant clauses and the intermediate clauses derived during
the refutation. The selected transition clauses are freshly
committed using independent VOLE shares, and consistency
checks ensure that each matches an entry in the Design ROM.
This allows each proof to use a reduced formula while
remaining bound to the same committed design.

To ensure that the freshly committed clauses match clauses from the original design, the protocol checks the Design ROM reads for consistency
with its stored entries and performs a batched polynomial
equality check between the retrieved clauses and their fresh
commitments in the Refutation ROM. As a result, this ensures every imported clause in a Refutation ROM is certified to be consistent with the corresponding clause in the committed Design ROM.




\subsection{Consistent Invariant Representation}
The invariant is reused in positive and negated forms across different time frames. To avoid the exponential blowup caused by directly converting $\neg Inv$ into CNF, we adopt the Plaisted--Greenbaum transformation~\cite{plaisted1986structure} to obtain an equisatisfiable CNF formula. For example, negating the invariant $Inv = (a \lor b) \land (c \lor d) \land (e \lor f)$ and applying distributive expansion yields eight CNF clauses. The Plaisted--Greenbaum transformation instead introduces three auxiliary variables and requires only seven clauses, avoiding exponential growth for larger invariants.

To preserve literal correspondence between $Inv_0$ and $\neg Inv_1$ in the Step obligation, we use a fixed public offset $\delta_{\mathrm{frame}}$ such that
\[
    \phi(l_i^1) = \phi(l_i^0) + \delta_{\mathrm{frame}}.
\]

\subsection{Circuit Simulation}
Safety checking alone does not ensure that the committed circuit implements the intended functionality; for example, a circuit whose state never changes may trivially satisfy the target safety property. In practical hardware verification flows, simulation-based checking is commonly performed before formal verification to validate basic functional behavior. Following this practice, we introduce $\Pi_{\text{ZK-Sim}}$, which allows the verifier to challenge with the same committed circuit with multiple arbitrarily selected inputs and verify the corresponding outputs in zero knowledge.

In our protocol $\Pi_{\text{ZK-Sim}}$, the verifier selects an assignment of inputs and latches, and sends it to the prover. The prover locally simulates the committed circuit $M$ by one transition and returns the corresponding next state. The two parties then execute a zero-knowledge SAT proof showing that the state transition pair satisfies the committed circuit. Fig.\ref{fig:prot_simu} presents the detailed protocol for proving the correctness of circuit simulation.

A key difference from $\Pi_{P3}$ in ZK-CEC is how the assignment of internal literals is hidden. In $\Pi_{P3}$, the prover reveals the encoded internal literals $\phi(l)$ to the verifier. The polarity of each individual literal remains hidden because the encoding of secret literals is pseudorandomized by a keyed hash function. However, this approach is only suitable for a one-time proof.
If the same circuit is evaluated repeatedly, revealing the encoded literals across multiple executions allows the verifier to correlate the encodings and infer polarity relations between internal literals.

As the verifier may request several one-step simulations of
the same committed design, each with different input and
current-state latch values. To prevent the verifier from
comparing internal literal encodings across these queries, in $\Pi_{\text{ZK-Sim}}$, the encoded literal $\phi(l_i)$ is represented as a committed value $[\phi(l_i)]$, and a committed clause polynomial $[\mathrm{Poly}[c_j]]$ is evaluated at this committed point without revealing $\phi(l_i)$ in plaintext. Such an evaluation is no longer a local linear operation: evaluating a degree-$d$ polynomial at a committed point requires $d$ committed multiplications in the VOLE backend.


\begin{figure}[tbp]
    \centering
    \fbox{
        \begin{minipage}{0.95\linewidth}
            \vspace{0.5em}
            \centering
            \textbf{\underline{Protocol $\Pi_{\text{ZK-Sim}}$}}
            \vspace{0.5em}

            \raggedright

            \textbf{Input:}
            The prover knows the transition circuit $F$. Both parties hold commitments $[\Phi_F]$ to the clauses
            of $F$.
            The verifier knows the public interfaces
            of $F$.

            \textbf{Protocol:}
            \begin{enumerate}[leftmargin=*]
                \item
                The verifier selects an input-and-latch Boolean assignment $\omega_{\mathrm{init}}$ and sends it to the prover.

                \item
                The prover locally evaluates $F$ on $\omega_{\mathrm{init}}$, obtaining the corresponding next-frame latch assignment $\omega_{\mathrm{res}}$ and a complete assignment $\omega$ to the circuit literals. The prover then sends $\omega_{\mathrm{res}}$ to the verifier.

                \item
                The prover commits to the encoded literals in $\omega$.

                \item
                The two parties open and check that the committed literals $[\omega_{\mathrm{init}}]$ and $[\omega_{\mathrm{res}}]$ are consistent with $\omega_{\mathrm{init}}$ and $\omega_{\mathrm{res}}$, respectively.

                \item
                The two parties prove that $\omega$ is a consistent
                Boolean assignment, i.e., it does not contain a pair
                of complementary literals ($x$ and $\neg x$).
                Using the literal encoding in~\cite{shen2026proving} which assigns complementary literals
values whose sum equals a fixed public constant
$-\mathit{const}_{\mathrm{lit}}$, this is then checked by proving that
                $$
                    [\phi(l_i)]+[\phi(l_j)]+\mathit{const}_{\mathrm{lit}}\neq 0
                $$
                for every pair of committed literals
                $l_i,l_j\in\omega$.

                \item
                For every clause $c_j\in\Phi_F$, the two parties evaluate its committed polynomial $[\mathrm{Poly}[c_j]]$ at the \emph{committed} points $[\phi(l_i)]$ for all $l_i\in\omega$. The two parties open the obtained commitment and prove that
                $$\prod_{l_i\in\omega}\mathrm{Poly}[c_j]([\phi(l_i)])=[0].$$

                \item
                The verifier accepts the simulation result if all checks
confirm that the committed assignment is consistent,
matches the public inputs and returned outputs, and
satisfies every clause of $\Phi_F$.
            \end{enumerate}

        \end{minipage}
    }
    \caption{Protocol for proving the correctness of a  circuit simulation result in zero knowledge.}
    \label{fig:prot_simu}
\end{figure}

\subsection{Reducing ROM Accesses in Resolution Refutation}
We reduce the overhead of zero-knowledge refutation checking
by exploiting the publicly known position of each derived
clause. 
For example, consider two antecedent clauses
\[
    c_{k_i^l} = (x \lor a),
    \qquad
    c_{k_i^r} = (\neg x \lor b).
\]
Resolving on the pivot $x$
yields the resolvent
\[
    c_{|\Phi|+i} = (a \lor b).
\]
Here, $k_i^l$ and $k_i^r$ are the addresses of the antecedents
used in the $i$-th resolution step. These addresses must
remain hidden because they reveal which earlier clauses
are used in the proof. In contrast, the resolvent always
occupies the publicly known position $|\Phi|+i$, where
$|\Phi|$ is the number of input clauses. We therefore
retrieve the two antecedents through private ZK-ROM reads
and use the existing commitment of the resolvent directly.
This requires only two private reads per step while
keeping all three clauses hidden.

This optimization builds on the resolution-refutation
protocols from~\cite{luo2022proving,shen2026proving}. Their protocols first commit
to all input clauses and intermediate resolvents and initialize a ZK-ROM with them. Each resolution step then uses three
private \textsc{Read} operations to obtain fresh VOLE
commitments to the two antecedents $c_{k_i^l}$ and
$c_{k_i^r}$ and the resolvent $c_{|\Phi|+i}$.
Our optimization eliminates the third read while preserving
the privacy of the antecedent addresses.

For a refutation containing $R$ resolution steps, this
optimization reduces the number of private ZK-ROM reads
from $3R$ to $2R$. It eliminates $R$ fresh clause commitments
and the corresponding records from the ROM consistency
check.

\subsection{Zero-Knowledge Hardware Safety Certifying Protocol}
Fig.~\ref{fig:main-protocol} presents our complete protocol
$\Pi_{\text{ZK-HMC}}$ for certifying sequential hardware
safety in zero knowledge.
The prover holds the secret transition relation $F$, while the reset $R$, the safety predicate $P$, and the invariant ${Inv}$ are public. The inputs $I$ and the latches $L$ are also public, where $I_0\cup L_0 \cup L_1$ serve as the public shared interface.

In the protocol, the verifier checks the Base and Property obligations locally. The Step obligation is verified in zero knowledge. 
In addition to certifying safety, the verifier can use
$\Pi_{\text{ZK-Sim}}$ to check that the next-state latch
values returned by the prover agree with the committed
transition relation $F$ for chosen input and current-state
latch values.

The soundness and zero-knowledge properties of the protocol follow from the security of the VOLE-based ZK backend. Subcircuit binding and sound refutation checking ensure that acceptance establishes the Step obligation; together with the public Base and Property checks, this implies safety, except with negligible probability. Sequential composition preserves zero-knowledge relative to the leakage specified in Sec.~\ref{sec:threat_model}.

\begin{figure}[t]
\centering
\fbox{
\begin{minipage}{0.95\columnwidth}
            \vspace{0.5em}
            \centering
            \textbf{\underline{Protocol $\Pi_{\text{ZK-HMC}}$}}
            \vspace{0.5em}

\raggedright 

\textbf{Public input:}
 reset predicate $R$, safety predicate $P$, inductive invariant $\mathit{Inv}$, and public interface literals.

\textbf{Prover input:}
secret transition logic $F$ and a resolution refutation
for the Step obligation.

\textbf{Protocol:}

\textbf{1. Base and Property obligation checking.}
\begin{enumerate}
    \item The verifier checks $\Phi_{\text{base}}$ and $\Phi_{\text{bad}}$. It aborts if either formula is satisfiable.
\end{enumerate}

\textbf{2. ZK-ROM initialization.}
\begin{enumerate}
    \item The prover commits to the transition function CNF formula $\Phi_F$.
    \item The two parties initialize the Design ROM with the committed $\Phi_F$.
    \item The prover proves that $\Phi_F$ is satisfiable and satisfies the variable-isolation condition.
\end{enumerate}

\textbf{3. Circuit simulation.}
\begin{enumerate}
    \item The verifier may challenge the committed circuit with verifier-selected inputs. For each challenge, the two parties execute $\Pi_{\text{ZK-Sim}}$ on the commitments $[\Phi_F]$.
\end{enumerate}

\textbf{4. Step obligation checking.}
\begin{enumerate}
    \item The prover determines the transition clauses required
    by the witness subcircuit, reads their commitments from
    the Design ROM, and creates fresh VOLE commitments for witness circuit $F_w$.
    \item The two parties perform a polynomial-equality
    check proving that every commitment encodes the same
    clause as its Design-ROM read.
    \item The two parties initialize a Refutation ROM with
    (i) the prover-committed witness subcircuit clauses,
    (ii) the public clauses of $\Phi_{\mathsf{Inv}_0}$ and $\Phi_{\neg\mathsf{Inv}_1}$, and
    (iii) the prover-committed intermediate resolvents.
    \item For every resolution step, the parties read fresh VOLE shares of the two antecedents from the Refutation ROM and verify the resolution relation.
    \item The parties check that the final resolvent is the
    empty clause $\bot$ and authenticate the Refutation ROM.
\end{enumerate}

\textbf{Output.}
The verifier accepts iff all checks above accept.
\end{minipage}}
\caption{Main protocol for zero-knowledge hardware model checking.}
\label{fig:main-protocol}
\end{figure}

%% file: chapters/Implementation.tex
\section{Implementation and Evaluation}

\subsection{Implementation}

We implement our protocol\footnote{
    \url{https://github.com/NomadShen/ZKHMC}
} $\Pi_\text{ZK-HMC}$ based on the open-source code of ZK-CEC~\cite{shen2026proving}. We use the EMP-ZK library of the EMP-toolkit~\cite{emp_toolkit} as our VOLE-based ZK backend. 

We evaluate ZK-HMC on a cloud computing node that is equipped with AMD Rome 7H12 processors. In our experimental configuration, the prover and verifier run on the same node and communicate locally. We allocate 112 GB of RAM to each party. For clarity, we evaluate $\Pi_\text{ZK-Sim}$ and $\Pi_\text{ZK-HMC}$ separately, so the reported runtime of $\Pi_\text{ZK-HMC}$ excludes the runtime of circuit simulation.

For evaluation, we use HWMCC’25 benchmarks~\cite{hwmcc25}. We exclude instances with constraints and instances whose proof sizes cause out-of-memory errors. With that, a total of 46 AIG instances are included in our evaluation.

\subsection{Evaluation Results}

\begin{figure}[tbp]
\centerline{\includegraphics[width=9cm]{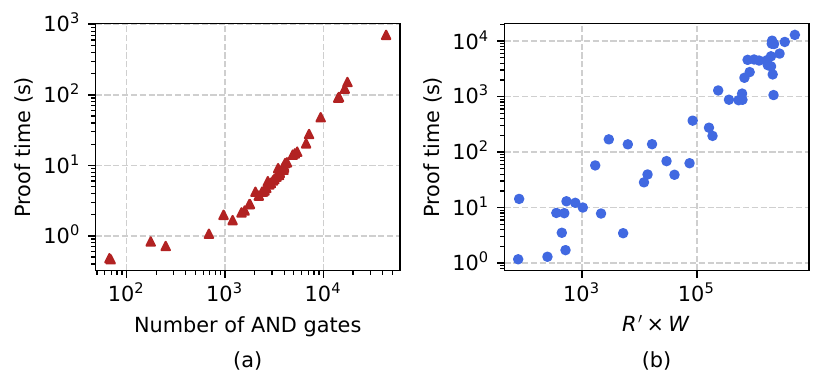}}
\caption{(a)~$\Pi_\text{ZK-Sim}$ Proving time vs. Number of AND Gates (b)~$\Pi_\text{ZK-HMC}$ Proving time vs. the product of the number of compressed resolution steps and refutation proof width.}
\label{fig:eval-zksim-zkhmc}
\end{figure}

\noindent
\textbf{ZK-Sim.}
Fig.~\ref{fig:eval-zksim-zkhmc}~(a) reports the runtime cost as the circuit size increases. Memory consumption remains below 2~GiB per party across all evaluated instances.
The dominant runtime overhead of $\Pi_\text{ZK-Sim}$ comes from step 5, which checks pairwise that the committed internal literals do not encode complementary assignments. For $n$ committed internal literals, this requires $O(n^2)$ pairwise checks. Therefore, the resulting runtime is expected to increase quadratically with the circuit size, which is also reflected in our measurements.


\noindent
\textbf{ZK-HMC.}
Fig.~\ref{fig:eval-zksim-zkhmc}~(b) plots the proof time against the refutation size, where $R'$ and $W$ denote the number of intermediate resolvents derived and the maximum width of the proof, respectively. The proof time exhibits an approximately linear trend on the log-log scale.
Table~\ref{tab:zkhmc} reports representative instances covering different circuit and certificate sizes, where $n_\text{AND}$ denotes the number of AND gates, $n_\text{Latch}$ denotes the number of latches, and $n_\text{Wit}$ denotes the number of AND gates in the witness circuit. 

The cost of ZK-HMC depends mainly on the size of the safety certificate being verified rather than the original circuit size. \texttt{cal49} and \texttt{hk56} contain nearly the same number of AND gates but have very different witness circuit and refutation proof sizes.
\texttt{mine3p38} and \texttt{stack2} contain roughly 17k AND gates, and their refutations are relatively small, with 67 and 95 derivations, respectively. However, their witness circuits differ substantially in size, and the proving time of \texttt{mine3p38} is approximately three times that of \texttt{stack2}. Therefore, the size of the witness circuit also affects the proving time. The result of \texttt{mine3p38} further illustrates that a large witness circuit does not necessarily translate into a high cost when the corresponding proof remains compact.

Furthermore, optimizing zero-knowledge resolution reduces proof time by an average of $32.7\%$ for fully unfolded refutations and $4.7\%$ for compressed proofs.


\begin{table}[tbp]
\centering
\caption{Evaluation results of $\Pi_{\text{ZK-HMC}}$ on selected designs.}
\label{tab:zkhmc}
\setlength{\tabcolsep}{3.5pt}
\begin{tabular}{l|cccccc}
\toprule
\textbf{Design} & \textbf{$n_\text{AND}$} & \textbf{$n_\text{Latch}$} & \textbf{$n_\text{Wit}$} & \textbf{$R'$} & \textbf{Time (s)} & \textbf{Comm. (MiB)} \\
\midrule
\texttt{bcuvis32} & 67 & 11 & 33 & 13 & 1.171 & 11.216 \\
\texttt{cal49} & 2914 & 149 & 96 & 65 & 10.020 & 113.634 \\
\texttt{hk56} & 2918 & 221 & 1952 & 5502 & 3503.950 & 25263.440 \\
\texttt{hk96} & 3904 & 485 & 3155 & 7933 & 12936.600 & 65372.200 \\
\texttt{mine3p38} & 16466 & 229 & 16459 & 67 & 169.543 & 1901.976 \\
\texttt{stack2} & 17531 & 2060 & 86 & 95 & 57.521 & 605.546 \\
\texttt{cal78} & 43270 & 482 & 1198 & 1104 & 1289.830 & 6759.561 \\
\bottomrule
\end{tabular}
\end{table}

%% file: chapters/Conclusion.tex
\section{Conclusion}

This paper presents ZK-HMC, a zero-knowledge protocol for proving the safety of a secret sequential circuit without revealing its transition logic. ZK-HMC verifies three SAT formulas required by a safety certificate, with the Step obligation checked against the private transition relation, using a hierarchical ZK-ROM for subcircuit binding and $\Pi_\text{ZK-Sim}$ for functional assurance. Finally, we implement and evaluate our protocol on HWMCC'25 benchmarks. Future work includes extending the framework to liveness checking and algebraic proof certificates for arithmetic circuits.

%% file: chapters/Acknowledgement.tex
\section*{Acknowledgment}
ChatGPT was used to edit the grammar and improve the wording of this paper. The code implementing the proposed protocol was developed with assistance from Codex.
This work was supported in part by the Dutch Research Council (NWO) through the Veni Talent Program (Grant DOI 10.61686/LVEAO81318). Chenglu Jin is (partially) supported by project
CiCS of the research programme Gravitation, which is (partly)
financed by the Dutch Research Council (NWO) under the grant
024.006.037.